\documentclass[12pt]{article}

\usepackage{amsmath}
\usepackage{amssymb}
\usepackage{bm}
\usepackage{graphicx}
\usepackage{xcolor}
\usepackage{geometry}
\usepackage{float}
\usepackage{setspace} 
\begin{document}

\title{ Statistical Mechanics of Supramolecular Chirality: The Collective Origin of Slow Dynamics}

\author{
Biman Bagchi\\
Solid State and Structural Chemistry Unit\\
Indian Institute of Science, Bangalore 560012, India\\
\texttt{profbiman@gmail.com; bbagchi@iisc.ernet.in}
}

\date{}

\maketitle

\begin{abstract}
Chirality develops over weeks in some supramolecular assemblies.
In benzene-1,3,5-tricarboxamide polymers, circular dichroism
nearly doubles over four weeks, while the helical wave number
increases by only $7\%$ and molecular exchange slows.
We develop a statistical-mechanical theory coupling local chiral
packing to orientational twist, the spatial rotation of the
mean molecular orientation, distinct from the backbone twist
of individual polymers. This coupling reduces the collective
restoring force, producing critical slowing down despite finite
uncoupled relaxation times. The theory also describes spontaneous
chiral ordering and enhanced chiral susceptibility. Assuming
quasi-equilibrium and circular dichroism proportional to chiral
order, aging data imply a $1.9$-fold increase in the ratio of
twist stiffness to chiral coupling. Polyacetylene experiments
indicate amplification factors of order $10^3$.
Absolute relaxation times remain unexplained.
\end{abstract}


\section{Introduction}

The dynamics of chiral supramolecular assemblies exhibits
several unusual and, in many respects, poorly understood
features. Perhaps the most striking among these is the
extraordinarily slow emergence and relaxation of collective
chirality, often accompanied by subtle changes in the
geometry of the assembled structures. Helical ribbons,
fibers, tubules, supramolecular polymers, and certain
liquid crystalline phases provide a rich variety of systems
in which to explore such phenomena. In addition to the
unusually long relaxation times, these systems can exhibit
a remarkable amplification of weak molecular chiral biases
and, even in the absence of such biases, spontaneous breaking
of mirror symmetry. The physical origin of these collective
phenomena, particularly their unusual dynamics, remains
incompletely understood. Does the slow development of
supramolecular chirality reflect intrinsically slow molecular
rearrangements, or can such slowness emerge from cooperative
interactions and the coupling between different collective
degrees of freedom? In the present work, we explore the
latter possibility within a statistical-mechanical framework.

A particularly striking example of such anomalous dynamics
is provided by the recent experiments of Schoenmakers and
coworkers on a water-soluble benzene-1,3,5-tricarboxamide
(BTA) supramolecular polymer possessing weak isotopic chirality
\cite{Schoenmakers2022}. The circular dichroism signal at
213 and 250 nm nearly doubles during four weeks of
equilibration, with most of the change occurring during
the first two weeks. Over the same period, the double-helical
half-pitch decreases only from $19.9\pm0.4$ to $18.6\pm0.4$ nm.
Hydrogen--deuterium exchange measurements reveal a simultaneous
slowing down of molecular exchange, with the fully deuterated
population after 72 h decreasing from approximately $70.0\%$
in the one-day sample to $59.5\%$ in the four-week sample.
Two aspects of these observations are particularly intriguing:
the exceptionally long time scale over which the collective
chiral response evolves, and the markedly different changes
in optical chirality, helical geometry, and molecular exchange.
These observations suggest that collective chiral ordering
involves dynamical processes that cannot be adequately described
by a single structural variable or relaxation time. Understanding
the possible collective origin of these dynamical anomalies
constitutes the principal motivation of the present study.

An equally remarkable manifestation of cooperativity is provided
by the experiments of Ikai and coworkers on dynamic
biphenylylacetylene copolymers \cite{Ikai2023}. Introduction of
only $0.3$--$0.5$ mol\% of a chiral monomer into chains otherwise
composed of achiral repeat units is sufficient to produce
essentially complete one-handed helicity. Their analysis based
on a one-dimensional Ising model yielded a representative
helix-reversal free-energy penalty of $20.6$ kJ mol$^{-1}$,
with mismatch penalties of $1.29$ and $4.63$ kJ mol$^{-1}$
for two different chiral substituents. These results illustrate
how the energetic cost of reversing an established helical
domain can enable a remarkably small molecular chiral bias
to influence the handedness of a much larger structure.

A theoretical understanding of these phenomena must begin
with the interaction between neighboring molecules. In earlier
work, Nandi and Bagchi developed effective intermolecular
pair potentials for chiral amphiphilic assemblies, taking
into account the stereochemical arrangement of chemical groups
surrounding a chiral center
\cite{NandiBagchiJACS1996,NandiBagchiJPCA1997}.
These studies demonstrated that molecular stereochemistry can
generate a preferred finite relative twist between neighboring
molecules, providing a microscopic origin for the intrinsic
bending tendency and handedness of helical amphiphilic
assemblies. An important physical conclusion of these studies
was that molecular chirality does not determine mesoscopic
morphology directly. Rather, it first influences intermolecular
packing, whose subsequent cooperative organization can give
rise to a helical structure.

Several important theoretical studies have addressed complementary
aspects of collective chiral ordering and its dynamics. In an early
study, Selinger and coworkers developed a Landau theory of spontaneous
chiral symmetry breaking in Langmuir monolayers and smectic films,
demonstrating that the coupling between a chiral order parameter
and spatial variations of molecular orientation can generate complex
supramolecular patterns \cite{SelingerPRL1993}.
Of particular relevance to the present work is the subsequent study
by Parsouzi and coworkers of the collective fluctuation modes in
twist--bend nematic liquid crystals \cite{ParsouziPRX2016}.
Using a Landau--de Gennes free energy incorporating coupled
orientational and polarization fields, these authors demonstrated
how the coupling renormalizes the elastic response and gives rise
to distinct collective relaxation modes. Their theoretical
predictions for the temperature dependence of the relaxation
rates were in quantitative agreement with dynamic light-scattering
measurements. The theoretical formulation developed in the present
work is closely related in spirit and mathematical structure to
this approach, although our primary order parameter describes
local chiral intermolecular association rather than polarization,
and couples to orientational twist rather than director bend.
The underlying phenomenon of collective mode softening belongs
to the broader framework of dynamic critical phenomena developed
by Hohenberg and Halperin \cite{HohenbergHalperin1977}.
An alternative and complementary mechanism for slow chiral
ordering was identified by Korevaar and coworkers
\cite{KorevaarPNAS2013}, who demonstrated that competition between
assembly pathways and the sequestration of molecules in metastable
aggregates can substantially retard the development of collective
handedness. Thus, slow supramolecular chiral dynamics can have
both thermodynamic and kinetic origins. The specific question
addressed here is whether the coupling between intermolecular
chiral association and collective orientational deformation can
itself generate exceptionally long relaxation times in
supramolecular assemblies.

A series of recent theoretical studies has examined
complementary aspects of polymer morphology, helix formation,
handedness selection, and helix dynamics. In the first of
these studies, we developed a field-theoretic free-energy
description of morphological transitions in semiflexible
polymers in poor solvents \cite{BagchiJCPMorphology2026}.
The theory incorporated monomer density, nematic orientational
order, and chain bending rigidity within a common framework.
Competition between attractive interactions and chain stiffness
was shown to give rise to several distinct conformational
regimes, including coils, globules, toroids, and rod-like
bundles. The possibility of a globule--rod--toroid triple
point was also identified. An important question emerging
from this analysis was why helical conformations, in contrast
to these other ordered morphologies, are rarely encountered
in simulations of polymer collapse.

This question was addressed in a subsequent study in which
we identified two physically distinct mechanisms of helix
stabilization \cite{BagchiJPCB2026}. The first originates
from geometrical and steric packing constraints, which can
select a preferred helical radius and pitch without introducing
an explicit molecular chiral bias. Left- and right-handed
helices are then energetically degenerate, allowing spontaneous
selection of handedness. The second mechanism originates
from attractive interactions between monomers separated by
a characteristic distance along the polymer backbone.
Commensurability between these interactions and the chain
geometry permits cooperative stabilization of helical structures.
These results demonstrate that helix formation requires
additional physical ingredients beyond isotropic attraction
and bending rigidity, and identify two complementary routes
through which helical and chiral organization can emerge.

In a subsequent statistical-mechanical study, we developed
a three-state Ising transfer-matrix theory that distinguishes
the coil state from right- and left-handed helical states
\cite{BagchiJCPHandedness2026}. A central result was the
identification of two distinct cooperative length scales,
one associated with helix--coil ordering and the other
with the persistence of handedness. The energetic penalties
associated with helix--coil boundaries and handedness
reversals need not be identical. Consequently, a small
local stereochemical bias can be amplified over extended
helical domains. This distinction between the formation
of helical structure and the persistence of its handedness
provides an important conceptual basis for the present work.

The dynamics of helix formation in a single fluctuating
polymer chain was investigated separately in our recent
study of living helices \cite{BagchiJCPLivingHelices2026}.
Here, a finite helical segment was treated as a dynamical
entity that can nucleate, grow, shrink, migrate, and
eventually disappear through stochastic motion of its
boundaries. A multistep nucleation mechanism was proposed
in which the formation of a constrained pre-nucleus
precedes cooperative growth and the selection and
propagation of local handedness. By formulating the
problem as a stochastic process in helical segment size,
analytical expressions for helix formation times and
lifetimes were obtained within a mean first-passage-time
framework. For representative parameters appropriate
to flexible polymers and peptide segments, the estimated
time scales lie in the nanosecond to sub-microsecond
range. The present problem is substantially different.
We are concerned with the emergence of collective
handedness in assemblies containing many interacting
molecules, where additional cooperative and elastic
degrees of freedom can introduce much longer time
scales than those of individual helical segments.

A particularly intriguing situation arises when the
constituent molecules are achiral. The microscopic
interactions then possess mirror symmetry, yet the
assembled phase may develop a preferred handedness
through spontaneous symmetry breaking. We discussed above, important
theoretical developments concerning spontaneous
chiral ordering and its coupling to orientational
deformation have been made in the context of Langmuir
monolayers, smectic films, and liquid crystalline
materials \cite{SelingerPRL1993,SelingerARCM2022}.
Supramolecular chirality can
therefore arise either through cooperative amplification
of an existing molecular bias or through spontaneous
breaking of mirror symmetry. Experimental manifestations
of both mechanisms are discussed in Sec.~II.

Recent investigations of supramolecular polymers and
biomolecular assemblies have added a further dimension
to the problem. The handedness of an assembly can
depend sensitively on its pathway of formation, and
need not be determined solely by the stereochemistry
of its constituent molecules. Chirality inversion,
hierarchical transfer of handedness, and sequence-dependent
selection of supramolecular morphology have been observed
in a variety of systems
\cite{FuNatCommun2024,ChengAngew2024,OmosunNatCommun2024,
FernandoARCB2025}. These observations emphasize the
necessity of treating supramolecular chirality as an
independent collective variable with its own thermodynamics
and dynamics.

The objective of the present work is to develop a
statistical-mechanical framework for this collective
variable. Starting from an effective intermolecular
interaction, we introduce a chiral-association field
$\eta({\bf r})$ defined in terms of the signed local
twists of intermolecular contacts. The central physical
idea is that this collective chiral field couples to
orientational twist,
${\bf n}\cdot(\nabla\times{\bf n})$, where ${\bf n}$
is the local orientational director. The resulting
physical hierarchy is

\begin{equation}
\begin{aligned}
\text{molecular interaction}
&\longrightarrow
\text{local twist-active packing}
\longrightarrow
\eta({\bf r})
\\
&\longrightarrow
\text{collective orientational twist}
\longrightarrow
\text{helical morphology}.
\end{aligned}
\label{eq:hierarchy}
\end{equation}

\begin{figure}
    \centering
    \includegraphics[width=0.75\linewidth]{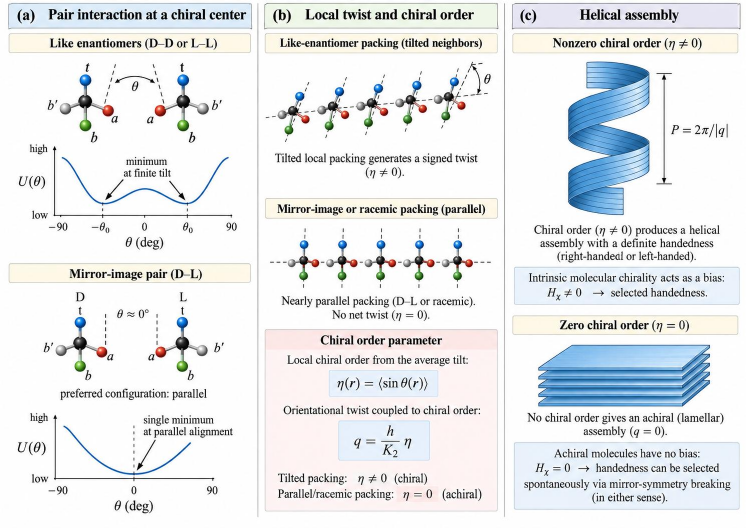}
    \caption{
Schematic illustration of the multiscale route from microscopic
intermolecular interactions to collective supramolecular chirality.
The first column shows the effective interaction between neighboring
molecules, following the physical picture of earlier pair-potential
studies: like-handed neighbors favor a twisted local packing, whereas
the unlike pair favors a single minimum corresponding to the parallel
configuration.  The second column shows how these microscopic packing
preferences generate locally chiral molecular arrangements with
positive or negative signed twist.  The third column represents the
coarse-grained consequence of these local motifs: a collective chiral
order parameter $\eta({\bf r})$ and its coupling to orientational twist,
which together lead to mesoscopic helical organization of the assembly.
The figure summarizes the basic conceptual hierarchy used in the
present work, namely intermolecular interaction $\rightarrow$ local
chiral packing $\rightarrow$ collective chiral order and helical
assembly.
}
    \label{fig:Figure1_Interactions}
\end{figure}

The equilibrium theory developed below describes the
onset of spontaneous chiral ordering, the enhancement
of chiral susceptibility, and the cooperative amplification
of weak molecular chiral biases. An important consequence
of coupling collective chirality to orientational
elasticity is the modification of the thermodynamic
condition for spontaneous chiral symmetry breaking.
The dynamical theory reveals two coupled relaxation
modes, the slower of which becomes soft near the
chiral instability. This provides a collective mechanism
for slow chiral ordering, even when the relaxation
rates of the individual uncoupled variables remain
finite. We also investigate the structure and dynamics
of domains of opposite handedness.

In the latter part of this work, we examine the
quantitative implications of the theory in the light
of available experimental results. Particular emphasis
is placed on distinguishing molecular chirality,
collective chiral order, geometrical twist, and
molecular exchange. While the present theory identifies
physical mechanisms that can give rise to strong
amplification and slow collective relaxation, a
quantitative microscopic explanation of the full
range of experimentally observed time scales and the
selection of complex helical morphologies remains
a considerable challenge. We shall discuss explicitly
both the predictions of the present theory and the
limitations that need to be overcome in future work.

\section{Experimental Investigations: Molecular Chirality, Spontaneous Symmetry
Breaking, and Chiral Amplification}

A broad range of experiments has established that supramolecular
handedness can arise through several physically distinct routes.
In some systems the constituent molecules are intrinsically chiral and
their stereochemistry is transferred to a mesoscopic helical structure.
In others, achiral molecules organize into chiral domains or helices by
spontaneous breaking of mirror symmetry.  A third important class is
provided by polymers and supramolecular polymers in which a very small
molecular chiral bias produces a disproportionately large macroscopic
helical response.  These experimental observations motivate a theory
that distinguishes molecular chirality from collective chiral order
while allowing the two to be coupled.

\subsection{Chiral amphiphiles, lipid tubules, and helical membrane
assemblies}

Some of the earliest direct evidence for the connection between
molecular chirality and mesoscopic morphology came from self-assembled
lipid tubules and related amphiphilic structures.  Diacetylenic lipids
were found to self-assemble into cylindrical tubules with dimensions
many orders of magnitude larger than the molecular scale.  Circular
dichroism measurements by Schnur, Ratna, Selinger, Singh, Jyothi, and
Easwaran provided direct evidence that tubule formation is associated
with a chiral molecular packing arrangement
\cite{SchnurScience1994}.  The importance of this result is that the
observed chirality was not merely an optical property of an isolated
molecule; it was associated with the collective packing responsible for
the morphology of the aggregate.  Subsequent circular-dichroism studies
of phospholipid tubules further established a close connection between
local chiral organization and the handedness of the resulting
supramolecular structure \cite{SpectorPNAS1996}.

These lipid and amphiphilic systems provided the experimental setting
for microscopic models in which neighboring chiral molecules possess a
preferred relative orientation.  The original effective-pair-potential
approach of Nandi and Bagchi was motivated by precisely this class of
systems and sought to determine how molecular stereochemistry can
produce an intrinsic local twisting or bending tendency
\cite{NandiBagchiJACS1996,NandiBagchiJPCA1997}.  The important lesson
from the experiments, however, is that the observed morphology is a
collective property: local chiral packing must propagate coherently
through a large number of intermolecular contacts before a ribbon,
tubule, or helix is produced.

\subsection{Chirality from achiral molecules: Spontaneous symmetry breaking}

An especially important class of experiments demonstrates that
molecular chirality is not required for a chiral condensed phase.
Viswanathan, Zasadzinski, and Schwartz studied Langmuir--Blodgett films
formed from achiral molecules and observed spontaneous separation into
domains of opposite chirality \cite{ViswanathanNature1994}.  The two
domain types were related by mirror symmetry, demonstrating directly
that an achiral molecular system can select locally one of two
degenerate chiral packing states.  This result provides a particularly
clear experimental realization of spontaneous chiral symmetry breaking.

A second landmark example was reported by Link, Natale, Shao,
Maclennan, Clark, K\"orblova, and Walba for smectic phases formed by
achiral bent-core molecules \cite{LinkScience1997}.  The molecules
possess no permanent molecular handedness, yet the smectic layers
develop macroscopic chiral domains.  Polar ordering within a layer and
molecular tilt combine to generate a chiral layer structure, and the two
possible signs of the tilt correspond to opposite handedness.  The
experiments revealed both racemic and uniformly chiral layered states
and demonstrated that the handedness is a collective property of the
ordered phase rather than a property imposed by the molecular
constituents.

Related experiments on achiral bent-core nematic liquid crystals have
shown that positively and negatively twisted domains can coexist over a
substantial temperature interval.  Salter and coworkers observed
achiral planar regions together with stable domains of both signs of
chirality in an aligned device \cite{SalterPRE2009}.  Application of a
sufficiently strong electric field transformed the chiral domains into
an achiral state.  This observation is particularly significant for a
dynamical theory because it demonstrates that the collective handedness
is a switchable mesoscopic degree of freedom.

A striking three-dimensional analogue is provided by the twist-bend
nematic phase of achiral molecular dimers.  Chen and coworkers used
freeze-fracture transmission electron microscopy and other structural
measurements to establish a heliconical nematic ground state with a
nanoscale pitch in the achiral dimer CB7CB
\cite{ChenPNAS2013}.  The observed modulation is primarily
orientational rather than a conventional smectic density wave.  Thus an
achiral molecular fluid can spontaneously develop a helical director
field.  This experiment provides especially direct support for a
description in which an emergent chiral variable couples to collective
orientational twist.

These examples establish an important general principle.  Mirror
symmetry of the constituent molecules does not imply mirror symmetry of
the assembled state.  Local packing, tilt, polar ordering, or elastic
frustration can create two equivalent collective states of opposite
handedness, and the system can spontaneously select one of them.

\subsection{Helical polymers and cooperative amplification of molecular chirality}

A different but closely related class of experiments is provided by
dynamic helical polymers.  The polyisocyanate studies of Green and
coworkers demonstrated that a polymer containing long helical segments
can respond extraordinarily strongly to a small molecular chiral bias.
In the original ``sergeants-and-soldiers'' experiment, a relatively
small fraction of optically active monomer units imposed a strong
preference for one helical sense on a polymer containing predominantly
achiral units \cite{GreenJACS1989}.  The resulting optical activity was
far greater than would be expected from a simple additive contribution
of the chiral monomers.

A complementary ``majority-rules'' experiment showed that a small
enantiomeric excess in a copolymer formed from mirror-image monomers can
produce a large excess of one polymer helical sense
\cite{GreenJACS1995}.  The response is strongly nonlinear: the
macroscopic helicity is governed by the slight majority of one
enantiomer rather than varying linearly with molecular enantiomeric
excess.

The physical basis of this sensitivity was developed experimentally and
statistically by Green, Peterson, Sato, Teramoto, Cook, and Lifson
\cite{GreenScience1995}.  Polyisocyanates contain extended right- and
left-handed helical blocks separated by relatively infrequent and
mobile helix reversals.  Consequently, an extremely small free-energy
difference between the two helical senses can generate a large change
in the populations of the corresponding helical domains.  These
experiments provide one of the clearest demonstrations that microscopic
chiral information can be cooperatively amplified over mesoscopic
length scales.

The robustness of the phenomenon was further demonstrated by
polyisocyanates containing nearly racemic chiral units diluted by a
large fraction of achiral monomers.  Strong optical activity persisted
even under such dilution, showing that the collective helical response
is governed by correlations along the chain rather than by the local
concentration of stereogenic centers alone
\cite{GreenJACS1999}.  Related experiments showed that chiral small
molecules can transform a lyotropic nematic polyisocyanate into a
cholesteric phase, thereby linking molecular chiral bias, polymer
helical preference, and macroscopic director twist
\cite{GreenJACS1998}.

\subsection{Dynamic supramolecular polymers}

The same amplification principles occur in noncovalent supramolecular
polymers, where the constituent molecules continuously exchange between
aggregates and solution.  This class of systems is particularly
relevant to a dynamical theory because the handedness itself can
reorganize on experimentally accessible time scales.

Smulders, Schenning, and Meijer studied chiral and achiral
$C_{3}$-symmetric discotic triamides that assemble cooperatively into
helical stacks \cite{SmuldersJACS2008}.  Temperature-dependent
UV--visible and circular-dichroism measurements showed strong
cooperativity and a pronounced sergeants-and-soldiers effect: a small
fraction of chiral molecules strongly biased the handedness of stacks
composed largely of achiral molecules.  Importantly, the experiments
also showed rapid exchange between free molecules and stacks and fast
interconversion between opposite helical senses at room temperature.
Thus the macroscopic handedness is a genuinely dynamical collective
variable.

Majority-rule behavior has also been observed directly in
supramolecular helical stacks of $C_{3}$-symmetric molecules
\cite{PalmansJACS2005}.  Circular-dichroism measurements exhibited a
strongly nonlinear dependence on enantiomeric composition, closely
analogous to the behavior of covalent polyisocyanates.  Temperature
dependent studies of benzene-1,3,5-tricarboxamide-based supramolecular
polymers further showed that the magnitude of chiral amplification can
be tuned strongly by temperature \cite{SmuldersJACS2010}.  These
experiments demonstrate that the balance among intermolecular
association, helix reversal, and local stereochemical mismatch controls
the collective handedness.

More recent experiments on oligo(phenylene ethynylene)
tricarboxamides have combined sergeants-and-soldiers and majority-rule
measurements to extract the thermodynamic penalties associated with
helix reversal and stereochemical mismatch
\cite{OPEJACS2019}.  Such measurements are especially useful for a
statistical-mechanical description because they provide direct
experimental access to energetic parameters governing cooperative
helical order.

\subsection{Formation of  supramolecular polymers
formed from achiral monomers}

The connection between spontaneous symmetry breaking and
supramolecular polymerization is demonstrated particularly clearly by
the experiments of Karunakaran, Cafferty, Weigert-Mu\~noz, Schuster,
and Hud \cite{KarunakaranAngew2019}.  Achiral nucleobase-mimicking
monomers in aqueous solution spontaneously assembled into macroscopic
homochiral domains of supramolecular polymers.  Because the starting
monomers were achiral, the two possible helical senses were initially
equivalent.  Nevertheless, individual domains selected one handedness.

An exceptionally small amount of a chiral derivative was sufficient to
bias the assembly strongly toward a single handedness.  Thus the same
system displays both spontaneous chiral symmetry breaking in the
absence of an external molecular bias and strong chiral amplification
when a weak bias is introduced.  This experiment is therefore
particularly close to the physical situation considered in the present
theory.

Another example is provided by the achiral oligo(urea)
peptidomimetic studied by Jones and coworkers
\cite{JonesNatChem2019}.  The molecules first assemble into
supramolecular helices, which subsequently associate into fibrils and
then into braided higher-order structures.  The work illustrates how
chirality generated at one supramolecular level can propagate
hierarchically to larger length scales even when the molecular building
block itself is achiral.

\subsection{Peptides, proteins, and amyloid assemblies}

Biopolymer and peptide systems provide another important testing ground
because molecular stereochemistry, secondary structure, and
supramolecular packing all contribute to the final handedness.
Experiments on synthetic $\beta$-sheet-forming peptides composed
entirely of L- or D-amino acids showed that the two enantiomeric
peptides form nanofibers with opposite twist senses, whereas mixtures
of the two enantiomers can suppress fibril formation and instead form
different aggregate morphologies \cite{MiharaJACS2005}.  These results
demonstrate directly that stereospecific intermolecular packing can
control both handedness and the morphology of peptide assemblies.

Rubin and coworkers used high-resolution electron microscopy to study
the chirality of amyloid suprastructures
\cite{RubinJACS2008}.  Amyloid fibrils formed by
A$\beta_{1-40}$ and hen lysozyme were observed to form left-handed
helical suprastructures, whereas fibrils formed by the N-terminal
segment of serum amyloid A displayed the opposite handedness.  The
corresponding enantiomeric peptide reversed the observed handedness.
These findings established that supramolecular chirality is determined
not simply by the stereochemistry of individual amino acids but also by
the detailed molecular organization within the fibril.

This conclusion was strengthened by subsequent vibrational circular
dichroism and microscopy studies of several amyloid-forming proteins and
peptides \cite{KurouskiJACS2013}.  The sign of the supramolecular
chirality was found to correlate with the major fibril morphology.
Left-handed filament organization was associated with twisted or
braided morphologies, whereas the opposite filament chirality was
associated with flatter, tape-like structures.  Environmental
conditions such as pH could alter the supramolecular handedness without
changing the basic cross-$\beta$ character of the aggregate, showing
that chirality is sensitive to intermolecular organization and not only
to local secondary structure.

Short amphiphilic peptides provide an even more controlled molecular
system.  Wang and coworkers studied several pairs of enantiomeric and
diastereomeric short peptides using atomic-force microscopy, scanning
electron microscopy, circular dichroism, and molecular simulation
\cite{WangJACS2017}.  They found that the chirality of different
residues played distinct roles: the stereochemistry of the terminal
lysine controlled the handedness of the resulting nanofibrils, whereas
the hydrophobic isoleucine residues largely determined the circular
dichroism response.  This separation demonstrates that optical
chirality and morphological chirality need not be controlled by exactly
the same microscopic structural element.

Experiments on heterochiral peptide sequences have further shown that
mixing L- and D-residues can generate helical tapes and other
hierarchical structures that differ from those formed by the
corresponding homochiral peptides \cite{HeterochiralJACS2020}.
Consequently, peptide systems offer a broad experimental range from
direct transfer of amino-acid chirality to collective handedness,
through chirality inversion, to structures whose morphology is
controlled by the stereochemical pattern of the entire assembly.

\subsection{Evolved general picture from experimental studies}

Taken together, the above experiments reveal several recurring features.
First, local molecular chirality can be transmitted cooperatively to
much larger length scales, as in lipid tubules, helical polymers, and
peptide fibrils.  Second, achiral molecules can form left- and
right-handed mesoscopic domains or helices by spontaneous symmetry
breaking, as demonstrated in Langmuir--Blodgett films, bent-core liquid
crystals, twist-bend nematics, and supramolecular polymers.  Third,
systems close to equal populations of the two handed states can be
extraordinarily sensitive to weak chiral perturbations, leading to the
sergeants-and-soldiers and majority-rule effects.  Fourth, handedness
can be a dynamical variable: helices interconvert, chiral domains can be
switched by external fields, and supramolecular polymers continuously
exchange their constituent molecules.

These observations suggest that molecular chirality and
supramolecular chirality should not be identified with one another.
The experimentally relevant quantity is instead the collective
organization of locally twist-active contacts.  Molecular
stereochemistry can bias this collective variable, but collective
chirality can also appear spontaneously when the molecular Hamiltonian
itself is mirror symmetric.  The equilibrium and dynamical theories
developed below are intended to describe both limits within a common framework.

\section{Microscopic Origin of Local Twist}

Local twist is often an energy expensive step because the elastic force against twist could be large. This is often the reason that helices are hard to find in molecular simulations of linear polymers.

We consider a dense molecular assembly in which the orientation of
molecule $i$ is represented by a unit vector ${\bf u}_i$. The relative
twist between neighboring molecules $i$ and $j$ is denoted by
$\Delta\psi_{ij}$.

The microscopic input is an effective pair potential,

\begin{equation}
U_{\rm eff}
=
U_{\rm eff}
\left(
r_{ij},
\Delta\psi_{ij},
\Omega_{ij}
\right),
\label{eq:pairpotential}
\end{equation}

where $r_{ij}$ is the intermolecular separation and $\Omega_{ij}$
represents additional relative orientational variables.

For intrinsically chiral molecules the effective pair potential need not
be symmetric under reversal of the relative twist. Near a local minimum
one may write

\begin{equation}
U_{\rm eff}
\simeq
-\epsilon
+
\frac{K_{\psi}}{2}
\left(
\Delta\psi_{ij}
-
\Delta\psi^{0}_{ij}
\right)^2
+
\cdots ,
\label{eq:chiralpair}
\end{equation}

where $\Delta\psi^{0}_{ij}$ is the preferred local twist.

For two enantiomeric species denoted by $\chi_i=\pm 1$, a simple
representation is

\begin{equation}
\Delta\psi^{0}_{LL}=+\psi_0,
\qquad
\Delta\psi^{0}_{DD}=-\psi_0,
\qquad
\Delta\psi^{0}_{LD}\simeq 0.
\label{eq:preferredtwist_chiral}
\end{equation}

The microscopic chirality therefore acts as an explicit bias selecting
the sign of the local twist.

\subsection{Achiral molecules and degenerate twisted packing}

For an achiral molecule the microscopic interaction must satisfy mirror symmetry,

\begin{equation}
U_{\rm eff}(\Delta\psi)
=
U_{\rm eff}(-\Delta\psi).
\label{eq:mirror}
\end{equation}

Equation~(\ref{eq:mirror}) does not require the minimum of the potential
to occur at $\Delta\psi=0$. A symmetric interaction can possess two
degenerate minima at

\begin{equation}
\Delta\psi^{0}=+\psi_0
\qquad
\text{and}
\qquad
\Delta\psi^{0}=-\psi_0.
\label{eq:doubleminima}
\end{equation}

For small twist angles, the simplest local representation is

\begin{equation}
U_{\rm eff}(\Delta\psi)
=
U_0
+
\frac{\alpha}{2}(\Delta\psi)^2
+
\frac{\beta}{4}(\Delta\psi)^4,
\label{eq:localdoublewell}
\end{equation}

where $\beta>0$. When $\alpha<0$, the two minima occur at

\begin{equation}
\psi_0
=
\left(
-\frac{\alpha}{\beta}
\right)^{1/2}.
\label{eq:psi0}
\end{equation}

An isolated pair therefore possesses no net handedness: the
$+\psi_0$ and $-\psi_0$ states are exactly degenerate. Macroscopic
chirality requires cooperative many-body ordering among such local
twist-active contacts.

\subsection{The Coarse-Grained Chiral Field}

We introduce a local contact variable $B_{ij}$, with $B_{ij}=1$ when
molecules $i$ and $j$ form a close-packed twist-active contact and
$B_{ij}=0$ otherwise.

The signed bond chirality is defined by

\begin{equation}
\kappa_{ij}
=
B_{ij}
\sin
\left(
\Delta\psi_{ij}
\right).
\label{eq:bondchirality}
\end{equation}

For small twist angles,

\begin{equation}
\kappa_{ij}
\simeq
B_{ij}\Delta\psi_{ij}.
\label{eq:smalltwist}
\end{equation}

We now coarse-grain over a volume or area $V({\bf r})$ centered at
${\bf r}$ and define

\begin{equation}
\eta({\bf r})
=
\frac{1}{N_{\bf r}}
\sum_{\langle ij\rangle\in V({\bf r})}
\left\langle
B_{ij}
\sin
\left(
\Delta\psi_{ij}
\right)
\right\rangle .
\label{eq:eta}
\end{equation}

The field $\eta({\bf r})$ is a pseudoscalar. It changes sign under
mirror reflection,

\begin{equation}
\eta
\longrightarrow
-\eta.
\label{eq:etasymmetry}
\end{equation}

It is important to distinguish three levels of description:
molecular chirality is a property of an individual molecule, bond
chirality is a property of a local intermolecular contact, and
$\eta({\bf r})$ is a collective coarse-grained order parameter.

For intrinsically chiral molecules, molecular stereochemistry biases
the sign of $\eta$. For achiral molecules, no such bias exists and
nonzero $\eta$ must arise spontaneously.
%

\section{Equilibrium Theory and Chiral Amplification}

We introduce a local orientational director ${\bf n}({\bf r})$ with

\begin{equation}
{\bf n}^2=1.
\label{eq:norm}
\end{equation}

The local twist of the orientational field is measured by the
pseudoscalar

\begin{equation}
q({\bf r})
=
{\bf n}\cdot
\nabla\times{\bf n}.
\label{eq:qdefinition}
\end{equation}

The simplest equilibrium free-energy functional containing both
chiral association and orientational elasticity is

\begin{equation}
F[\eta,{\bf n}]
=
\int d{\bf r}
\left[
f_{\eta}
+
f_{\rm Frank}
+
f_{\rm c}
\right].
\label{eq:fullF}
\end{equation}

For an achiral system the local chiral free energy must be even in
$\eta$,

\begin{equation}
f_{\eta}
=
\frac{a}{2}\eta^2
+
\frac{b}{4}\eta^4
+
\frac{c}{2}
(\nabla\eta)^2,
\label{eq:feta}
\end{equation}

where $b>0$.

The orientational elastic energy is

\begin{equation}
f_{\rm Frank}
=
\frac{K_1}{2}
(\nabla\cdot{\bf n})^2
+
\frac{K_2}{2}
\left(
{\bf n}\cdot\nabla\times{\bf n}
\right)^2
+
\frac{K_3}{2}
\left|
{\bf n}\times\nabla\times{\bf n}
\right|^2 .
\label{eq:frank}
\end{equation}

The lowest-order symmetry-allowed coupling between the chiral field
and orientational twist is

\begin{equation}
f_{\rm c}
=
-h\eta
{\bf n}\cdot\nabla\times{\bf n}.
\label{eq:coupling}
\end{equation}

Both $\eta$ and ${\bf n}\cdot\nabla\times{\bf n}$ are pseudoscalars,
so their product is invariant under spatial inversion.

\subsection{Equilibrium relation between chirality and twist}

For a spatially uniform twisted state, we retain only the twist
contribution and write

\begin{equation}
f(\eta,q)
=
\frac{a}{2}\eta^2
+
\frac{b}{4}\eta^4
+
\frac{K_2}{2}q^2
-
h\eta q.
\label{eq:fetaq}
\end{equation}

Minimization with respect to $q$ gives

\begin{equation}
\frac{\partial f}{\partial q}
=
K_2q-h\eta
=
0,
\label{eq:minq}
\end{equation}

and hence

\begin{equation}
q
=
\frac{h}{K_2}\eta.
\label{eq:qeta}
\end{equation}

The helical twist therefore appears simultaneously with the chiral
association field.

Substitution of Eq.~(\ref{eq:qeta}) into Eq.~(\ref{eq:fetaq}) gives

\begin{equation}
f_{\rm eff}(\eta)
=
\frac{1}{2}
\left(
a-\frac{h^2}{K_2}
\right)
\eta^2
+
\frac{b}{4}\eta^4.
\label{eq:feffective}
\end{equation}

We define

\begin{equation}
a_{\rm eff}
=
a-\frac{h^2}{K_2}.
\label{eq:aeff}
\end{equation}

The coupling to the orientational field therefore renormalizes the
location of the chiral transition.

\subsection{Spontaneous chiral symmetry breaking}

For

\begin{equation}
a_{\rm eff}>0,
\label{eq:above}
\end{equation}

the equilibrium state is

\begin{equation}
\eta_{\rm eq}=0,
\qquad
q_{\rm eq}=0.
\label{eq:achiralphase}
\end{equation}

When

\begin{equation}
a_{\rm eff}<0,
\label{eq:below}
\end{equation}

two symmetry-related equilibrium states appear,

\begin{equation}
\eta_{\rm eq}
=
\pm
\left(
-\frac{a_{\rm eff}}{b}
\right)^{1/2}.
\label{eq:etaeq}
\end{equation}

The associated twists are

\begin{equation}
q_{\rm eq}
=
\pm
\frac{h}{K_2}
\left(
-\frac{a_{\rm eff}}{b}
\right)^{1/2}.
\label{eq:qeq}
\end{equation}

The two signs correspond to the two possible macroscopic handednesses.
The microscopic Hamiltonian remains achiral, but the equilibrium state
spontaneously breaks mirror symmetry.


\subsection{Intrinsic Molecular Chirality as a Symmetry-Breaking Field}

Intrinsic molecular chirality does not itself constitute the collective
order parameter $\eta$.  Rather, molecular stereochemistry generates a
bias in the relative stability of local twists of opposite sign.  At the
coarse-grained level this bias is represented by a field $H_{\chi}$
conjugate to $\eta$,

\begin{equation}
f_{\chi}
=
-H_{\chi}\eta.
\label{eq:field}
\end{equation}

The effective free-energy density therefore becomes

\begin{equation}
f_{\rm eff}(\eta)
=
\frac{a_{\rm eff}}{2}\eta^2
+
\frac{b}{4}\eta^4
-
H_{\chi}\eta.
\label{eq:biasedfreeenergy}
\end{equation}

The equilibrium value of the chiral order parameter is determined by

\begin{equation}
a_{\rm eff}\eta
+
b\eta^3
-
H_{\chi}
=
0.
\label{eq:equilibriumfield}
\end{equation}

The quantity $H_{\chi}$ should be interpreted as the net molecular
chiral bias acting on the collective assembly.  It changes sign upon
interchanging the two enantiomers and vanishes when the microscopic
system has no net handed bias.  Thus an achiral molecular system, or a
perfectly racemic system in which the two molecular chiralities occur
with equal statistical weight, corresponds to

\begin{equation}
H_{\chi}=0.
\label{eq:hzero}
\end{equation}

A pure enantiomer, a nonzero enantiomeric excess, or a dilute chiral
dopant generally produces

\begin{equation}
H_{\chi}\neq0.
\label{eq:hnonzero}
\end{equation}

For weak bias in the disordered regime, $a_{\rm eff}>0$, Eq.~(\ref{eq:equilibriumfield})
gives to leading order

\begin{equation}
\eta
\simeq
\frac{H_{\chi}}{a_{\rm eff}}.
\label{eq:linear_chiral_response}
\end{equation}

The collective response can therefore become very large when
$a_{\rm eff}$ is small.  This result provides the simplest connection
between a weak microscopic chiral perturbation and strong
supramolecular amplification.

For $a_{\rm eff}<0$ and $H_{\chi}=0$, the two states
$\eta=\pm\eta_0$ are exactly degenerate and the system chooses its
handedness spontaneously.  A nonzero $H_{\chi}$ lifts this degeneracy
and selects one of the two states.  Consequently, the spontaneously
chiral achiral system and the intrinsically biased chiral system are
two limiting cases of the same free-energy description, but only the
former possesses an exact mirror-symmetry-breaking transition.

\begin{table}[H]
\centering
\caption{Central fields and parameters of the equilibrium theory and
their physical interpretation.  The distinction between the microscopic
chiral bias $H_{\chi}$, the collective chiral order parameter $\eta$,
and the orientational twist $q$ is central to the present formulation.
Only combinations of parameters that can in principle be related to
experiment are emphasized.}
\label{tab:parameters}
\small
\renewcommand{\arraystretch}{1.25}
\begin{tabular}{p{1.6cm} p{4.0cm} p{4.6cm} p{4.7cm}}
\hline
\textbf{Quantity}
&
\textbf{Definition / role}
&
\textbf{Physical meaning}
&
\textbf{Experimental connection}
\\
\hline

$\eta({\bf r})$
&
Coarse-grained average of the signed local bond chirality,
$\kappa_{ij}=B_{ij}\sin\Delta\psi_{ij}$
&
Collective pseudoscalar order parameter describing local
supramolecular handedness
&
Related to the imbalance between opposite handed states; optical
activity and circular dichroism provide possible probes of its
spatially averaged value
\\

${\bf n}({\bf r})$
&
Local orientational director
&
Describes the mesoscopic orientation of the molecular assembly
&
Accessible through structural scattering, microscopy, and
birefringence measurements
\\

$q({\bf r})$
&
$q={\bf n}\cdot\nabla\times{\bf n}$
&
Local orientational twist; changes sign under reversal of handedness
&
Determines the helical pitch through
$P=2\pi/|q|$ for a uniform helix
\\

$a$
&
Quadratic coefficient of the local chiral free energy
&
Bare tendency toward or against collective chiral ordering
&
May depend on temperature, concentration, solvent, or other
thermodynamic control variables
\\

$b$
&
Quartic coefficient, $b>0$
&
Stabilizes the magnitude of the ordered chiral state
&
Controls the saturation value
$|\eta_{\rm eq}|\sim(-a_{\rm eff}/b)^{1/2}$
\\

$c$
&
Coefficient of $(\nabla\eta)^2/2$
&
Penalty for spatial variation of supramolecular handedness
&
Controls the correlation length and, below the transition,
the width and energy of chiral domain walls
\\

$K_{1},K_{2},K_{3}$
&
Frank elastic constants
&
Resistance to splay, twist, and bend of the orientational field
&
$K_{2}$ is directly relevant to helical twisting and may be
constrained by elastic or structural measurements
\\

$h$
&
Coefficient of the coupling
$-h\eta\,{\bf n}\cdot\nabla\times{\bf n}$
&
Strength of conversion between collective chiral order and
orientational twist
&
Together with $K_{2}$ determines
$q=(h/K_{2})\eta$; experiment therefore constrains the ratio
$h/K_{2}$
\\

$H_{\chi}$
&
Field conjugate to $\eta$, entering as $-H_{\chi}\eta$
&
Explicit molecular chiral bias; vanishes for an achiral molecular
Hamiltonian
&
Can arise from molecular stereochemistry, enantiomeric excess,
or a dilute chiral dopant
\\

$a_{\rm eff}$
&
$a_{\rm eff}=a-h^{2}/K_{2}$
&
Renormalized distance from the spontaneous chiral instability
after orientational relaxation
&
Controls the onset of spontaneous chirality and the strength
of the response to a weak chiral bias
\\

\hline
\end{tabular}
\end{table}

%
\section{Dynamics of Chirality and Twist}

In the disordered phase we consider small fluctuations about
$\eta=0$. To quadratic order,

\begin{equation}
F_{\eta}^{(2)}
=
\frac{1}{2}
\int d{\bf r}
\left[
a_{\rm eff}\eta^2
+
c(\nabla\eta)^2
\right].
\label{eq:quadraticF}
\end{equation}

The Fourier-space fluctuation spectrum is therefore

\begin{equation}
\left\langle
|\eta_{\bf k}|^2
\right\rangle
=
\frac{k_{\rm B}T}
{a_{\rm eff}+ck^2}.
\label{eq:structurefactor}
\end{equation}

The correlation length is

\begin{equation}
\xi_{\eta}
=
\left(
\frac{c}{a_{\rm eff}}
\right)^{1/2}.
\label{eq:xi}
\end{equation}

At the mean-field level the zero-wave-vector chiral susceptibility is

\begin{equation}
\chi_{\eta}
=
\left(
\frac{\partial\eta}
{\partial H_{\chi}}
\right)_{H_{\chi}=0}
=
\frac{1}{a_{\rm eff}}.
\label{eq:susceptibility}
\end{equation}

Thus the response to a weak molecular chiral bias becomes strongly
enhanced as the spontaneous chiral transition is approached.

This provides a possible statistical-mechanical mechanism for
chiral amplification: a very small molecular asymmetry can generate
a much larger collective handedness when the chiral susceptibility is large.
%


We now consider the time evolution of the chiral-association field and
the orientational degrees of freedom. We first neglect macroscopic fluid
flow and formulate a purely relaxational theory.

Because $\eta$ describes local handedness rather than a conserved
density, its simplest dynamics is

\begin{equation}
\frac{\partial\eta({\bf r},t)}
{\partial t}
=
-\Gamma_{\eta}
\frac{\delta F}
{\delta\eta({\bf r},t)}
+
\zeta_{\eta}({\bf r},t),
\label{eq:etadynamics}
\end{equation}

where $\Gamma_{\eta}$ is a kinetic coefficient and $\zeta_{\eta}$ is
a thermal noise.

Using the free energy above gives

\begin{equation}
\frac{\partial\eta}
{\partial t}
=
-\Gamma_{\eta}
\left[
a\eta
+
b\eta^3
-
c\nabla^2\eta
-
h{\bf n}\cdot\nabla\times{\bf n}
-
H_{\chi}
\right]
+
\zeta_{\eta}.
\label{eq:etaexplicit}
\end{equation}

\subsection{Orientational dynamics}

The orientational field also relaxes toward the minimum of the same
free-energy functional. Schematically,

\begin{equation}
\frac{\partial{\bf n}}
{\partial t}
=
-\Gamma_n
{\cal P}_{\perp}
\frac{\delta F}
{\delta{\bf n}}
+
{\bm \zeta}_n,
\label{eq:ndynamics}
\end{equation}

where

\begin{equation}
{\cal P}_{\perp}
=
{\bf I}-{\bf n}{\bf n}
\label{eq:projector}
\end{equation}

projects the dynamics perpendicular to ${\bf n}$ and therefore preserves
the condition ${\bf n}^2=1$.

\subsection{Coupling between Chirality and Twist Modes}

To expose the basic dynamical physics, we introduce a coarse-grained
twist amplitude

\begin{equation}
q({\bf r},t)
=
{\bf n}\cdot\nabla\times{\bf n}.
\label{eq:qdynamic}
\end{equation}

Near the achiral state, we retain only terms quadratic in $\eta$ and $q$,

\begin{equation}
F^{(2)}
=
\frac{1}{2}
\int d{\bf r}
\left[
a\eta^2
+
c(\nabla\eta)^2
+
K_2q^2
+
D_q(\nabla q)^2
-
2h\eta q
\right].
\label{eq:quadraticcoupled}
\end{equation}

Here $D_q>0$ is the phenomenological stiffness coefficient
associated with spatial variations of the local twist field.

A minimal pair of relaxational equations is

\begin{equation}
\frac{\partial\eta}
{\partial t}
=
-\Gamma_{\eta}
\left[
a\eta
-
c\nabla^2\eta
-
hq
\right],
\label{eq:linear_eta}
\end{equation}

and

\begin{equation}
\frac{\partial q}
{\partial t}
=
-\Gamma_q
\left[
K_2q
-
h\eta
-
D_q\nabla^2q
\right].
\label{eq:linear_q}
\end{equation}

For a Fourier mode of wave vector ${\bf k}$,

\begin{equation}
\frac{\partial}{\partial t}
\begin{pmatrix}
\eta_{\bf k} \\
q_{\bf k}
\end{pmatrix}
=
-
{\bf M}(k)
\begin{pmatrix}
\eta_{\bf k} \\
q_{\bf k}
\end{pmatrix},
\label{eq:matrixdynamics}
\end{equation}

where

\begin{equation}
{\bf M}(k)
=
\begin{pmatrix}
\Gamma_{\eta}(a+ck^2) &
-\Gamma_{\eta}h
\\
-\Gamma_q h &
\Gamma_q(K_2+D_qk^2)
\end{pmatrix}.
\label{eq:Mmatrix}
\end{equation}

The two relaxation rates are the eigenvalues of
${\bf M}(k)$,

\begin{equation}
\lambda_{\pm}(k)
=
\frac{1}{2}
\left[
{\rm Tr}\,{\bf M}
\pm
\sqrt{
({\rm Tr}\,{\bf M})^2
-
4\det{\bf M}
}
\right].
\label{eq:eigenvalues}
\end{equation}

The slower eigenmode becomes soft when

\begin{equation}
aK_2-h^2
\rightarrow
0,
\label{eq:softcondition}
\end{equation}

which is equivalent to

\begin{equation}
a_{\rm eff}\rightarrow0.
\label{eq:softaeff}
\end{equation}

Thus the equilibrium instability and the dynamical slowing down occur at
the same transition.

\subsection{Can There Be a Critical Slowing Down?}

At long wavelengths, the relaxation time of the slow chiral mode is
expected to increase strongly near the transition.

Within the simplest mean-field relaxational description,

\begin{equation}
\tau_{\eta}
\sim
\frac{1}
{\Gamma_{\eta}a_{\rm eff}},
\label{eq:tau}
\end{equation}

while

\begin{equation}
\xi_{\eta}
\sim
a_{\rm eff}^{-1/2}.
\label{eq:xicritical}
\end{equation}

Consequently,

\begin{equation}
\tau_{\eta}
\sim
\xi_{\eta}^{\,z},
\qquad
z=2
\label{eq:zmeanfield}
\end{equation}

at the simplest Model-A-like level.

The value $z=2$ should be regarded as the mean-field or Gaussian
starting point. Coupling to orientational Goldstone modes,
hydrodynamic flow, defects, or additional conserved fields can modify
the asymptotic dynamic behavior.

=

\section{Chiral Domains and Coarsening}

Below the spontaneous chiral transition the free energy possesses two
degenerate states,

\begin{equation}
\eta=+\eta_0
\qquad
\text{and}
\qquad
\eta=-\eta_0.
\label{eq:twostates}
\end{equation}

A spatial interface can therefore separate domains of opposite
handedness. For a one-dimensional stationary wall, neglecting the
variation of the director beyond its local equilibrium response, the
effective free energy is

\begin{equation}
F_{\rm wall}
=
\int dx
\left[
\frac{c}{2}
\left(
\frac{d\eta}{dx}
\right)^2
+
\frac{a_{\rm eff}}{2}\eta^2
+
\frac{b}{4}\eta^4
\right].
\label{eq:wallF}
\end{equation}

The corresponding Euler--Lagrange equation is

\begin{equation}
c
\frac{d^2\eta}{dx^2}
=
a_{\rm eff}\eta
+
b\eta^3.
\label{eq:walleq}
\end{equation}

For $a_{\rm eff}<0$, the domain-wall solution has the familiar form

\begin{equation}
\eta(x)
=
\eta_0
\tanh
\left(
\frac{x}{\ell_{\rm w}}
\right),
\label{eq:wallsolution}
\end{equation}

where

\begin{equation}
\ell_{\rm w}
=
\left(
\frac{2c}
{|a_{\rm eff}|}
\right)^{1/2}.
\label{eq:wallwidth}
\end{equation}

Since

\begin{equation}
q(x)
=
\frac{h}{K_2}\eta(x),
\label{eq:qwall}
\end{equation}

the same interface is simultaneously a twist-reversal wall. The local
twist passes continuously through zero between left- and right-handed
domains.

\subsection{Coarsening following a quench}

This is really interesting, and in a certain sense, reminiscent of the coarsening observed in spinodal decomposition of binary mixtures.

If an initially achiral state is quenched below the transition,
left- and right-handed domains should nucleate and grow.

For purely relaxational dynamics of a nonconserved scalar order
parameter, the characteristic domain scale is expected at the simplest
level to obey

\begin{equation}
L(t)
\sim
t^{1/2}.
\label{eq:coarsening}
\end{equation}

The coupling to orientational elasticity introduces an additional length
and time scale, and the crossover from local chiral ordering to fully
developed helical morphology may therefore involve more than one
dynamical regime.


The preceding theory describes relaxational dynamics in the absence of
macroscopic flow. A complete theory of a fluid membrane, liquid-crystal
assembly, or deformable amphiphilic aggregate should also include a
velocity field ${\bf v}({\bf r},t)$.

The chiral field is then advected,

\begin{equation}
\frac{\partial\eta}{\partial t}
+
{\bf v}\cdot\nabla\eta
=
-\Gamma_{\eta}
\frac{\delta F}{\delta\eta}
+
\zeta_{\eta}.
\label{eq:advectedeta}
\end{equation}

The director dynamics acquires rotational and flow-alignment terms,

\begin{equation}
\left(
\frac{\partial}{\partial t}
+
{\bf v}\cdot\nabla
\right)
{\bf n}
=
{\bm \Omega}\cdot{\bf n}
+
\lambda
{\bf D}\cdot{\bf n}
-
\Gamma_n
{\cal P}_{\perp}
\frac{\delta F}{\delta{\bf n}}
+
\cdots ,
\label{eq:hydron}
\end{equation}

where

\begin{equation}
D_{\alpha\beta}
=
\frac{1}{2}
\left(
\partial_{\alpha}v_{\beta}
+
\partial_{\beta}v_{\alpha}
\right)
\label{eq:Dtensor}
\end{equation}

is the symmetric strain-rate tensor and

\begin{equation}
\Omega_{\alpha\beta}
=
\frac{1}{2}
\left(
\partial_{\alpha}v_{\beta}
-
\partial_{\beta}v_{\alpha}
\right)
\label{eq:Omega}
\end{equation}

is the local vorticity tensor.

The velocity field satisfies momentum conservation,

\begin{equation}
\rho
\left(
\frac{\partial}{\partial t}
+
{\bf v}\cdot\nabla
\right)
{\bf v}
=
-\nabla p
+
\nabla\cdot{\bm \sigma},
\label{eq:momentum}
\end{equation}

where the stress tensor contains viscous, orientational, and
chiral contributions.

The full hydrodynamic theory therefore contains coupled fluctuations
of velocity, nematic orientation, and chiral association. Whether these
additional slow variables alter the dynamic critical behavior is an
important question that lies beyond the simplest relaxational theory.

\section{Relation to Landau--de Gennes Theory}

The director description assumes that the magnitude of orientational
order is already established. Close to the onset of nematic order it is
more appropriate to introduce the tensor order parameter

\begin{equation}
Q_{\alpha\beta}
=
\left\langle
u_{\alpha}u_{\beta}
-
\frac{1}{3}\delta_{\alpha\beta}
\right\rangle .
\label{eq:Qtensor}
\end{equation}

The equilibrium theory can then be generalized to

\begin{equation}
F[Q,\eta]
=
F_{\rm LdG}[Q]
+
F_{\eta}[\eta]
+
F_{\rm int}[Q,\eta].
\label{eq:fullLdG}
\end{equation}

The lowest-order chiral gradient coupling has the schematic form

\begin{equation}
F_{\rm int}
\sim
-\lambda
\int d{\bf r}\,
\eta\,
\epsilon_{\alpha\beta\gamma}
Q_{\alpha\mu}
\partial_{\beta}
Q_{\gamma\mu}.
\label{eq:Qcoupling}
\end{equation}

This formulation allows both the magnitude of nematic order and the
chiral order parameter to become critical.

It also opens the possibility that nematic ordering and spontaneous
chiral ordering occur at distinct temperatures,

\begin{equation}
\text{isotropic}
\longrightarrow
\text{achiral nematic}
\longrightarrow
\text{chiral twisted state},
\label{eq:twotransitions}
\end{equation}

or that the two transitions strongly influence one another.


\section{Quantitative Consequences and Comparison with Experiment}

A useful theory of supramolecular chirality should account not only for
symmetry and scaling, but also for the magnitudes of experimentally
measured pitch, chiral amplification, and relaxation times.  We therefore
consider below three quantitative tests of the present framework.  The
first concerns the slow aging of a double-helical BTA supramolecular
polymer, the second the remarkably strong amplification of a sub-percent
population of chiral units in dynamic polyacetylenes, and the third the
absolute scale of spontaneous twist in the achiral twist--bend nematic.
We distinguish throughout between experimentally measured quantities,
parameters inferred from the present theory, and illustrative parameters
introduced only to estimate a time scale.

\subsection{Slow chiral ordering and pitch evolution in a BTA
supramolecular polymer}

Schoenmakers and coworkers studied the water-soluble
benzene-1,3,5-tricarboxamide BTA-$(S)$-D-C$_{12}$-EG$_4$, containing
three isotopically stereogenic centers, at a concentration of
$500\,\mu{\rm M}$ \cite{Schoenmakers2022}.  Three independent
measurements showed a remarkably slow evolution of the assembled state.
The circular-dichroism signal approximately doubled between the
one-day-old and four-week-old samples, with most of the change occurring
within the first two weeks.  Cryo-TEM gave a double-helical half-pitch
of $19.9\pm0.4$ nm after one day and $18.6\pm0.4$ nm after four weeks.
Hydrogen--deuterium exchange mass spectrometry showed that after
72 h in D$_2$O, $70.0\%$ of the one-day-old BTA molecules were fully
deuterated, whereas only $59.5\%$ of the four-week-old molecules were
fully deuterated.  Thus increasing chiral order is accompanied by a
modest tightening of the helix and a significant slowing of molecular
exchange.

Because the experimentally quoted length is a half-pitch, the
corresponding twist wave number is

\begin{equation}
q=\frac{\pi}{P_{1/2}}.
\label{eq:q_half_pitch}
\end{equation}

The two measured half-pitches therefore give

\begin{equation}
q_{\rm 1d}
=
\frac{\pi}{19.9\,{\rm nm}}
=
0.158\,{\rm nm}^{-1},
\qquad
q_{\rm 4w}
=
\frac{\pi}{18.6\,{\rm nm}}
=
0.169\,{\rm nm}^{-1}.
\label{eq:BTA_q_values}
\end{equation}

The geometrical twist therefore increases by only about $7\%$ during a
period in which the CD signal increases by approximately a factor of two.
This provides a particularly useful test of the relation derived above,

\begin{equation}
q=\frac{h}{K_2}\eta.
\label{eq:BTA_q_eta}
\end{equation}

To make the comparison quantitative, we make one explicit assumption:
the measured CD amplitude is taken, to first approximation, to be
proportional to the spatially averaged chiral order parameter $\eta$.
We normalize the four-week value to $\eta_{\rm 4w}=1$.  The approximate
factor-of-two increase in CD then corresponds to
$\eta_{\rm 1d}\simeq0.50$.  These values are not fitted parameters; they
are simply the normalized experimental CD amplitudes.

Equation~(\ref{eq:BTA_q_eta}) then gives

\begin{equation}
\left(\frac{K_2}{h}\right)_{\rm 1d}
=
\frac{\eta_{\rm 1d}}{q_{\rm 1d}}
=
3.17\,{\rm nm},
\qquad
\left(\frac{K_2}{h}\right)_{\rm 4w}
=
\frac{\eta_{\rm 4w}}{q_{\rm 4w}}
=
5.92\,{\rm nm}.
\label{eq:BTA_Kh}
\end{equation}

Thus, if the CD amplitude is approximately proportional to $\eta$, the
experimental data require

\begin{equation}
\frac{(K_2/h)_{\rm 4w}}
     {(K_2/h)_{\rm 1d}}
\simeq
1.87.
\label{eq:BTA_stiffening}
\end{equation}

In other words, the effective twist stiffness relative to the chiral
coupling increases by approximately $87\%$ during aging.  This result is
not obtained by fitting an adjustable elastic constant.  It follows
directly from the measured pitch ratio and the observed approximate
doubling of the CD signal, subject only to the assumption
${\rm CD}\propto\eta$.  The physical implication is that increasing
chiral order is accompanied by substantial stiffening or tighter packing.
This explains why the optical manifestation of chirality can nearly
double while the geometrical pitch changes by only about $7\%$.

The HDX experiment provides an independent measure of the slowing of
molecular exchange.  A full kinetic analysis requires at least two
populations because the experiment itself displays an initial fast
exchange followed by a slower component.  Nevertheless, it is useful to
define an operational single-rate quantity through

\begin{equation}
f_{\rm D}(t)=1-\exp(-k_{\rm ex}^{\rm eff}t),
\label{eq:effective_exchange}
\end{equation}

where $f_{\rm D}(72\,{\rm h})$ is identified with the fraction of fully
deuterated molecules.  This is only a one-number characterization of
the exchange and is not intended as a microscopic kinetic model.  The
measured fractions give

\begin{equation}
k_{\rm ex}^{\rm eff}(1{\rm d})
=
-\frac{\ln(1-0.700)}{72\,{\rm h}}
=
1.67\times10^{-2}\,{\rm h}^{-1},
\label{eq:kex_1d}
\end{equation}

and

\begin{equation}
k_{\rm ex}^{\rm eff}(4{\rm w})
=
-\frac{\ln(1-0.595)}{72\,{\rm h}}
=
1.26\times10^{-2}\,{\rm h}^{-1}.
\label{eq:kex_4w}
\end{equation}

The corresponding operational exchange times increase from about
$60$ h to about $80$ h.  Thus the aging process produces simultaneously
an approximately twofold increase of chiral optical order, a $7\%$
increase of the twist wave number, an inferred $87\%$ increase in
$K_2/h$, and roughly a one-third increase in this effective exchange
time.

The experiment also gives a rough time scale for the evolution of
$\eta$ itself.  To illustrate its magnitude, rather than to claim a
fit, we use the minimal single-relaxation form

\begin{equation}
\eta(t)
=
1-\frac{1}{2}
\exp\left[-\frac{t-t_0}{\tau_{\eta}}\right],
\qquad
t_0=1\,{\rm day}.
\label{eq:BTA_eta_time}
\end{equation}

Taking

\begin{equation}
\tau_{\eta}=7\,{\rm days}
\label{eq:BTA_tau_choice}
\end{equation}

gives $\eta\simeq0.92$ after two weeks and $\eta\simeq0.99$ after four
weeks.  The value $\tau_{\eta}=7$ days is therefore an illustrative
parameter chosen to reproduce the experimental statement that most of
the CD evolution occurs during the first two weeks and is nearly
complete after four weeks.  It is not a fitted relaxation time.
Time-resolved CD measurements at several intermediate aging times would
allow Eq.~(\ref{eq:BTA_eta_time}) and, more importantly, the assumption
of single-exponential relaxation to be tested directly.

\subsection{Chiral amplification by sparse chiral monomers in polyacetylenes}

The experiments of Ikai and coworkers provide a complementary
quantitative test in which the central observable is not a long
relaxation time but an extraordinarily large amplification of a very
small chiral population \cite{Ikai2023}.  In copolymers of an achiral
biphenylylacetylene with the strongly helix-inducing chiral monomer
$(R)$-3d, only $0.3$ mol\% chiral units produced essentially
$100\%$ helical-sense excess.  At $0.1$ mol\% the measured helical-sense
excess was approximately $78\%$, and even at $0.01$ mol\% it remained
approximately $16\%$.  Thus one chiral unit per roughly $330$ repeat
units can determine essentially the complete handedness of the polymer.

For the somewhat weaker chiral monomer $(R)$-3a, the corresponding
values were approximately $95\%$, $50\%$, and $8\%$ helical-sense excess
at $0.5$, $0.1$, and $0.01$ mol\%, respectively.  These measurements
provide considerably more stringent information than the statement
that ``a small amount of chiral material produces amplification.''

The experimental data were analyzed in Ref.~\cite{Ikai2023} using a
one-dimensional Ising model.  A representative common helix-reversal
penalty was

\begin{equation}
F=20.6\,{\rm kJ\,mol^{-1}},
\label{eq:F_Ikai}
\end{equation}

with mismatch penalties

\begin{equation}
J=1.29\,{\rm kJ\,mol^{-1}}
\label{eq:J_3a}
\end{equation}

for $(R)$-3a and

\begin{equation}
J=4.63\,{\rm kJ\,mol^{-1}}
\label{eq:J_3d}
\end{equation}

for $(R)$-3d.  At $T=298$ K, where
$RT=2.48\,{\rm kJ\,mol^{-1}}$, these correspond to

\begin{equation}
\frac{F}{RT}=8.31,
\qquad
\frac{J_{3a}}{RT}=0.52,
\qquad
\frac{J_{3d}}{RT}=1.87.
\label{eq:Ising_dimensionless}
\end{equation}

The numerical hierarchy is physically revealing.  Formation of a helix
reversal costs more than $8k_{\rm B}T$, whereas the local mismatch
penalty is of order $0.5$--$2k_{\rm B}T$.  Once one handed domain has
formed, reversing it is therefore much more expensive than imposing the
local stereochemical preference.  A very sparse population of chiral
units can consequently control a much larger cooperative domain.

The present continuum theory expresses the same physics through the
conjugate field $H_{\chi}$ and the large susceptibility of $\eta$.  For
a direct numerical comparison with the occupancy experiments it is
useful to employ a bounded two-state mean-field representation,

\begin{equation}
\eta(r)
=
\tanh(Gr),
\label{eq:tanh_amplification}
\end{equation}

where $r$ is the mole fraction of chiral repeat units and $G$ measures
the collective amplification.  Equation~(\ref{eq:tanh_amplification})
is used here only as a convenient bounded representation of the
two-state chiral response; it is not an additional microscopic fit to
the Ising model.

For the $(R)$-3d series we determine the single parameter $G$ from the
measured $78\%$ helical-sense excess at $r=0.001$.  This gives

\begin{equation}
G_{3d}
=
\frac{\tanh^{-1}(0.78)}{0.001}
\simeq
1.05\times10^{3}.
\label{eq:G3d}
\end{equation}

With no additional parameter, Eq.~(\ref{eq:tanh_amplification}) then
predicts

\begin{equation}
\eta(0.003)
=
\tanh(3.14)
=
0.996,
\label{eq:pred3d_high}
\end{equation}

in excellent agreement with the experimentally observed essentially
complete helicity at $0.3$ mol\%.  At the much lower concentration
$r=0.0001$, the same model gives

\begin{equation}
\eta(0.0001)
=
\tanh(0.105)
=
0.104,
\label{eq:pred3d_low}
\end{equation}

compared with the measured value of approximately $0.16$.  The
single-parameter coarse-grained form therefore captures the enormous
amplification and the approach to saturation but underestimates the
lowest-occupancy response.

The same exercise for $(R)$-3a, using the measured $50\%$ helical-sense
excess at $r=0.001$, gives

\begin{equation}
G_{3a}
=
\frac{\tanh^{-1}(0.50)}{0.001}
=
5.49\times10^{2}.
\label{eq:G3a}
\end{equation}

The theory then predicts

\begin{equation}
\eta(0.005)
=
0.992,
\qquad
\eta(0.0001)
=
0.055,
\label{eq:pred3a}
\end{equation}

to be compared with the experimental values of approximately $0.95$
and $0.08$, respectively.  The fact that the amplification parameter
for $(R)$-3d is approximately twice that of $(R)$-3a is consistent with
the substantially larger mismatch energy extracted independently from
the Ising analysis.

These comparisons should not be interpreted as replacing the detailed
one-dimensional Ising treatment of the polymer.  Their purpose is
different: they demonstrate that the coarse-grained chiral field used
in the present theory can reproduce, with one measured normalization
point and one amplification parameter, the observed transition from
sub-percent chiral occupancy to nearly saturated macroscopic
handedness.

\subsection{Spontaneous chirality in liquid crystals: Twist and bend in an achiral  nematic}

A particularly interesting example of spontaneous chiral symmetry
breaking is provided by the achiral molecular dimer CB7CB.
Freeze-fracture transmission electron microscopy and atomistic
simulations reveal a heliconical structure with a pitch of
approximately $8.3$ nm and a director cone angle of approximately
$25^\circ$ \cite{ChenPNAS2013}. This system introduces an additional
physical complexity not encountered in the pure-twist configuration
considered in Sec.~4, namely the simultaneous presence of twist
and bend deformations.

The director field of a heliconical structure can be expressed as

\begin{equation}
{\bf n}(z)
=
\left(
\sin\theta\cos kz,\,
\sin\theta\sin kz,\,
\cos\theta
\right),
\end{equation}

where $\theta$ is the cone angle and $k=2\pi/P$ is the geometrical
helical wave number. The corresponding director deformations are

\begin{align}
\nabla\cdot{\bf n} &= 0,\\
{\bf n}\cdot(\nabla\times{\bf n}) &= -k\sin^2\theta,\\
|{\bf n}\times(\nabla\times{\bf n})|
&= |k|\sin\theta\cos\theta.
\end{align}

Thus, the geometrical helical wave number should not be identified
with the local orientational twist $q$. Using the reported pitch
and cone angle, we obtain

\begin{equation}
|q_{\rm TB}|
=
\frac{2\pi}{8.3\,{\rm nm}}\sin^2 25^\circ
\simeq
0.135\,{\rm nm}^{-1}.
\label{eq:q_CB7CB}
\end{equation}

The magnitude of the corresponding bend deformation is approximately
$0.290\,{\rm nm}^{-1}$. Although the geometrical helical wave number
is $0.757\,{\rm nm}^{-1}$, the actual orientational twist is
considerably smaller. Moreover, the bend deformation is more than
twice the twist deformation in magnitude. It is therefore necessary
to retain both contributions to the orientational free energy.

Substitution of the heliconical director into the Frank free energy
and the chiral coupling term gives

\begin{equation}
f_{\rm orient}
=
\frac{K_2}{2}k^2\sin^4\theta
+
\frac{K_3}{2}k^2\sin^2\theta\cos^2\theta
+
h\eta k\sin^2\theta.
\end{equation}

Minimization with respect to $k$ at a fixed nonzero cone angle
yields

\begin{equation}
k_{\rm eq}
=
-\frac{h\eta}
{K_2\sin^2\theta+K_3\cos^2\theta}.
\end{equation}

The equilibrium local twist is therefore

\begin{equation}
q_{\rm eq}
=
\frac{h\eta}{K_2+K_3\cot^2\theta}.
\label{eq:CB7CB_hK}
\end{equation}

This expression generalizes the earlier pure-twist result,
$q=(h/K_2)\eta$, which is recovered when $\theta=90^\circ$.
For CB7CB, the experimental cone angle gives
$\cot^2\theta\simeq4.60$. The observed structure therefore
constrains the combination

\begin{equation}
\frac{|h\eta|}{K_2+4.60K_3}
\simeq
0.135\,{\rm nm}^{-1},
\end{equation}

within the assumed elastic description and for a prescribed cone
angle. It does not provide an independent determination of
$h/K_2$.

An important limitation of the present theory becomes apparent
when we also allow the cone angle to vary. Substitution of the
equilibrium wave number into the orientational free energy gives

\begin{equation}
f_{\rm orient}^{\rm min}
=
-\frac{h^2\eta^2}
{2(K_2+K_3\cot^2\theta)}.
\end{equation}

For positive Frank elastic constants, this contribution favors
$\theta=90^\circ$, corresponding to a pure-twist configuration.
The present minimal free-energy functional therefore does not
explain the stabilization of an intermediate cone angle or the
formation of the twist--bend nematic phase itself.

The microscopic origin of the heliconical structure requires
additional consideration of molecular shape, preferred local bend,
and the coupling between molecular packing and orientational
elasticity. Additional order parameters associated with local bend
or polar organization, together with appropriate higher-order
elastic terms, may be required for a satisfactory description.
The development of such a theory is a formidable problem and lies
beyond the scope of the present work.

Nevertheless, the CB7CB system demonstrates that spontaneous
chiral symmetry breaking in assemblies of achiral molecules
can be accompanied by more complex orientational deformations
than pure twist. It also illustrates why the geometrical pitch,
local orientational twist, and microscopic chiral order should
be treated as distinct physical quantities.

\subsection{Predictions and limitations of the theory}

The quantitative comparisons above separate three levels of result.
The BTA pitch values, CD evolution, HDX populations, polyacetylene
occupancies and helical-sense excesses, and the CB7CB pitch are measured
experimental quantities.  The ratios $K_2/h$ in
Eq.~(\ref{eq:BTA_Kh}), the amplification parameters $G_{3a}$ and
$G_{3d}$, and the effective exchange rates are quantities inferred by
applying the present coarse-grained description to those measurements.
The choice $\tau_{\eta}=7$ days in Eq.~(\ref{eq:BTA_tau_choice}) is
only an illustrative kinetic parameter and should not be regarded as a
fit.

Several predictions can now be tested directly.  First, if the CD
amplitude is approximately proportional to $\eta$, independent
measurements of the twist elastic response of the BTA assembly should
show a substantial increase during the same four-week aging period,
of order the factor $1.9$ inferred in
Eq.~(\ref{eq:BTA_stiffening}).  Second, time-resolved CD measurements
between one day and four weeks should determine whether the chiral
ordering time is indeed of order one week or whether more than one slow
mode is required.  Third, simultaneous measurements of CD and HDX-MS
should establish whether the collective relaxation time of handedness
and the monomer-exchange time remain distinct throughout aging.
Finally, for systems undergoing spontaneous symmetry breaking, direct
imaging should reveal left- and right-handed domains whose local twist
passes through zero at the domain boundary.

We do not at present assign numerical values to the domain-wall width
or the absolute critical relaxation time from the continuum theory.
Those quantities require independent estimates of $c$, $a_{\rm eff}$,
and the kinetic coefficient $\Gamma_{\eta}$.  Assigning numerical
values to them without such measurements would be arbitrary.  The
quantitative tests above therefore concentrate on observables for which
the experimental data already constrain the relevant combinations of
parameters.


\section{Discussion and Conclusions}

The principal objective of this work has been to explore
the physical origin of the extraordinarily slow development
and relaxation of chirality in supramolecular assemblies.
An important physical consideration is that the same
intermolecular interactions which stabilize chiral packing
can also hinder its subsequent reorganization. While an
isolated molecular segment may readily change its local
twist, such a rearrangement within an assembly can disrupt
favorable (orientational) contacts with neighboring molecules and require
a corresponding reorganization of their orientations.
The resulting free-energy bottleneck may have both energetic
and entropic origins: the disruption of established packing
and the restricted availability of configurations permitting
coordinated rearrangement. Our theory captures an essential
aspect of this physical constraint through the coupling
between local chiral association and collective orientational
twist. This coupling penalizes their independent rearrangement
while reducing the restoring force along a cooperative
relaxation mode. The latter effect provides an explicit
mechanism for slow chiral dynamics near the ordering
instability. A quantitative determination of the energetic
and entropic contributions to the rearrangement barrier,
however, requires a more microscopic description.

It is useful to distinguish the two levels of physical
organization involved in the problem. In an individual
polymer chain, helical handedness originates from the spatial
twisting of the backbone. The stereochemistry and relative
orientation of the side groups, together with steric
constraints and specific attractive interactions, can
influence the preferred sense of this twist. However,
an individual polymer composed of achiral monomers can
also develop helical handedness through cooperative
interactions and geometrical constraints. The formation,
stability, handedness selection, and stochastic dynamics
of such individual helical chains were investigated in
our earlier studies
\cite{BagchiJCPMorphology2026,BagchiJPCB2026,
BagchiJCPHandedness2026,BagchiJCPLivingHelices2026}.

In supramolecular assemblies, an additional level of
organization emerges from the interactions between neighboring
molecules or polymer chains. The relative orientation and
packing of these constituents can generate a preferred
intermolecular twist, as demonstrated in the earlier
microscopic studies of Nandi and Bagchi
\cite{NandiBagchiJACS1996,NandiBagchiJPCA1997}.
The handedness of an individual chain and the handedness
of an assembly of such chains are therefore distinct
physical properties. The latter depends not only on the
internal conformation of the constituent molecules but
also on the cooperative organization of their relative
positions and orientations. This additional level of
organization introduces new collective degrees of freedom
whose relaxation can be substantially slower than the
conformational dynamics of individual molecules.

The present theory attempts to describe this collective
level of chiral organization. Starting from the signed
local twists of intermolecular contacts, we construct
a coarse-grained chiral-association field $\eta({\bf r})$,
which couples to the orientational twist
$q={\bf n}\cdot(\nabla\times{\bf n})$. For intrinsically
chiral molecules, molecular stereochemistry introduces
a symmetry-breaking field conjugate to $\eta$. A weak
molecular bias can consequently be amplified when the
collective chiral susceptibility is large. For achiral
molecules, the microscopic interactions possess mirror
symmetry, but the assembly can spontaneously select
one of two symmetry-related collective handed states.
The same theoretical framework thus accommodates both
cooperative amplification of molecular chirality and
spontaneous generation of supramolecular chirality.

An important result of the equilibrium theory is that
collective chiral ordering and orientational deformation
are mutually reinforcing. In the pure-twist limit,
minimization of the free energy gives

\begin{equation*}
q_{\rm eq}=\frac{h}{K_2}\eta,
\end{equation*}

while orientational relaxation renormalizes the quadratic
coefficient of the chiral free energy according to

\begin{equation*}
a_{\rm eff}=a-\frac{h^2}{K_2}.
\end{equation*}

Thus, orientational elasticity does not merely respond
to the development of chirality but also modifies the
thermodynamic tendency towards chiral ordering. The
coupling can bring the assembly closer to a collective
instability, thereby enhancing its susceptibility to
even a weak molecular chiral bias.

The most significant dynamical consequence of this
coupling is the emergence of two collective relaxation
modes. In the long-wavelength limit, close to the
spontaneous chiral instability on the disordered side,
the relaxation rate of the slower mode is approximately

\begin{equation*}
\lambda_-
\simeq
\frac{\Gamma_\eta\Gamma_q K_2}
{\Gamma_\eta a+\Gamma_qK_2}
\left(a-\frac{h^2}{K_2}\right).
\end{equation*}

The uncoupled relaxation rates, $\Gamma_\eta a$ and
$\Gamma_qK_2$, can both remain finite, while the coupled
relaxation rate becomes progressively smaller as
$a_{\rm eff}$ approaches zero. The corresponding
relaxation time increases as

\begin{equation*}
\tau_{\rm slow}\propto a_{\rm eff}^{-1}.
\end{equation*}

The physical origin of this slowing down lies in the
mutual feedback between local chiral ordering and
collective orientational twist. An increase in collective
handedness favors orientational twisting, which in turn
stabilizes chiral ordering. Close to the instability,
this cooperative feedback substantially reduces the
restoring force associated with fluctuations along a
particular collective direction in the free-energy
landscape. Relaxation along this direction becomes slow
even though the individual microscopic processes need
not themselves be particularly slow. This provides
a possible physical mechanism for the emergence of
exceptionally long relaxation times in supramolecular
chiral assemblies.

Below the spontaneous ordering transition, the theory
also predicts domains of opposite handedness. Within
the local-equilibrium pure-twist approximation, a wall
separating these domains is simultaneously a chiral
domain wall and a twist-reversal wall. The theory
provides expressions for the domain-wall width and
describes the subsequent growth and coarsening of
chiral domains within the scalar relaxational limit.
The formation, motion, and disappearance of such
domains introduce additional collective processes
through which the development of macroscopic handedness
may be delayed.

The BTA supramolecular-polymer experiments provide a
particularly important motivation for the present theory
\cite{Schoenmakers2022}. During aging from one day to
four weeks, the circular dichroism signal increases by
approximately a factor of two, whereas the measured
half-pitch decreases only from $19.9\pm0.4$ to
$18.6\pm0.4$ nm. The corresponding geometrical helical
wave number increases by only about $7\%$. If the CD
amplitude is approximately proportional to $\eta$,
the measured helical wave number provides a suitable
measure of orientational twist, and the quasi-equilibrium
relation $q=(h/K_2)\eta$ remains applicable during aging,
the effective ratio $K_2/h$ increases by a factor
of approximately $1.87$. This could reflect an increase
in the twist stiffness, a change in the effective
chiral coupling, or a combination of both. Alternatively,
departures from quasi-equilibrium during the aging process
may invalidate the instantaneous proportionality between
$q$ and $\eta$.

The hydrogen--deuterium exchange measurements independently
show that molecular exchange slows during the same aging
process. These observations emphasize that collective
handedness, geometrical twist, and molecular exchange
are distinct dynamical quantities. Their characteristic
relaxation times need not be identical. While the
present theory identifies a collective mechanism capable
of producing slow chiral ordering, it does not establish
that the experimentally observed four-week evolution
originates from proximity to a chiral instability.
A quantitative explanation will require an extension
of the theory to include explicitly the coupling between
molecular exchange, structural reorganization, and
collective chiral relaxation.

The dynamic polyacetylene experiments provide a complementary
illustration of the extraordinary cooperativity associated
with chiral ordering \cite{Ikai2023}. A chiral-monomer
fraction of only $0.3$--$0.5$ mol\% can produce essentially
complete one-handed helicity. The helix-reversal energy
of $20.6$ kJ mol$^{-1}$ corresponds to approximately
$8.3\,k_{\rm B}T$ at room temperature, whereas the
mismatch energies are of order $0.5$--$1.9\,k_{\rm B}T$.
Thus, reversal of an established helical domain is
energetically expensive, allowing a sparse population
of chiral units to influence the handedness of a much
larger cooperative region. A phenomenological bounded
response, $\eta=\tanh(Gr)$, accounts approximately for
the observed near-saturation with amplification factors
of order $10^3$. These comparisons illustrate the
physical significance of collective chiral susceptibility,
although the numerical amplification factors are not
independent microscopic predictions of the present
continuum theory.

The analysis of the achiral twist--bend nematic provides
another important perspective on the limitations of the
theory. In a heliconical structure, both twist and bend
deformations are present, and the geometrical helical
wave number cannot be identified directly with the
local orientational twist. At a prescribed cone angle
$\theta$, the equilibrium relation becomes

\begin{equation*}
q_{\rm eq}
=
\frac{h\eta}{K_2+K_3\cot^2\theta}.
\end{equation*}

However, the present minimal free-energy functional,
with positive Frank elastic constants, does not explain
the stabilization of a finite cone angle. The selection
of such complex helical morphologies requires additional
physical ingredients associated with molecular shape,
preferred local bend, and higher-order elastic interactions.

Several predictions of the present theory can be tested
experimentally. Simultaneous time-resolved measurements
of circular dichroism and helical pitch could reveal
whether the two observables share a common long-time
relaxation mode and whether additional faster relaxation
processes are present. Independent measurements of the
elastic response and chiral susceptibility, as functions
of temperature or other appropriate thermodynamic
control parameters, could test the proposed connection
between enhanced susceptibility and slow collective
relaxation. Imaging of oppositely handed domains could
provide information about domain-wall widths and
coarsening dynamics. Time-resolved molecular-exchange
measurements would further help distinguish collective
chiral ordering from the dynamics of individual
molecular rearrangements.

We conclude that the unusually slow dynamics of
supramolecular chirality may emerge from cooperative
interactions at a level of organization substantially
different from that of individual molecular conformations.
The present work identifies coupling-induced softening
of a collective relaxation mode as one possible origin
of this slowness and connects it to the thermodynamic
conditions for chiral ordering and amplification.
A more comprehensive microscopic theory that predicts
the exceptionally long relaxation times, accounts
for the interplay between molecular exchange and
collective structural evolution, and explains the
selection of complex helical morphologies remains
a formidable challenge.


\end{document}